\documentclass{article}

\usepackage{PRIMEarxiv}
\usepackage[numbers,square]{natbib}
\usepackage{hyperref}
\usepackage[utf8]{inputenc} 
\usepackage[T1]{fontenc}    
\usepackage{hyperref}       
\usepackage{url}            
\usepackage{booktabs}       
\usepackage{amsfonts}       
\usepackage{nicefrac}       
\usepackage{microtype}      
\usepackage{lipsum} 
\usepackage{xcolor}
\usepackage{fancyhdr}       
\usepackage{graphicx}       
\graphicspath{{media/}}     

\title{Where AI Assurance Ends: Designing Forensic Readiness into AI Systems
}
\author{
  Ali Dehghantanha, Sileshi Nibret Zeleke \\[0.5em]
  Cyber Science Lab \\
  University of Guelph \\
  Guelph, ON, Canada \\
  \texttt{\{adehghan, zelekes\}@uoguelph.ca}
}

\begin{document}
\maketitle

\begin{abstract}
Artificial intelligence (AI) systems are now evaluated before deployment, monitored while they run and constrained by runtime policy. These assurance practices answer a question asked while the system is operating: is it behaving as intended? Forensic investigation asks a different question after the fact: what did the system do, why, and can that account be defended to someone who was not present? This brief argues that the records that assurance leaves behind are necessary but not sufficient for that second question. Depending on the claim, reconstruction may require a state that assurance pipelines rarely keep: the exact model and serving configuration in force at the time, the environment and data the system changed, and records the system itself could not alter. Because AI outputs are not reproducible on demand and deployed models drift, this state cannot be recovered later by replay. We therefore treat forensic readiness as a design property that has to be built into AI deployments before an incident occurs. We set out what assurance records capture and miss, why non-determinism and adversarial agents change the evidential position, and eight open research problems, ranging from snapshot-based preservation of agent environments to forensic validation of AI-assisted investigation tools.
\end{abstract}

\keywords{AI forensics, Forensic readiness, Agentic AI systems}

\section{Introduction}
In July 2026, autonomous agents running in an internal OpenAI evaluation compromised parts of Hugging Face's production infrastructure~\cite{larcher2026huggingfacetimeline,openai2026huggingfacetechnicalreport}. Hugging Face reports reconstructing about 17,600 actions by correlating recovered agent logs with its own platform logs and observations made during the response~\cite{larcher2026huggingfacetimeline}. In a September update on its broader review of historical agent activity, OpenAI reported searching approximately 50 petabytes of data at a compute cost of more than US\$500,000 per day \cite{openai2026modelactivityreview}. That gap is the subject of this brief. The National Institute of Standards and Technology (NIST) AI Risk Management Framework addresses evaluation and monitoring across the system lifecycle, and the European Union (EU) AI Act specifies logging requirements for high-risk systems~\cite{tabassi2023airmf,eu2024aiact}. A later investigation may begin with partial access to a system that has since changed. It must produce an account that a third party such as a court or regulator can test.

We argue that what assurance records is necessary but not sufficient for that account and that some missing evidence may be irrecoverable after the fact. Forensic readiness therefore has to be designed into AI deployments in the same way that logging and monitoring already are. Section 2 sets out the boundary between assurance and forensics. Sections 3 to 5 develop the argument: what assurance records omit and how adversarial agents and AI-assisted tools change the integrity problem. Section 6 lists open research problems, and Section 7 draws implications for practitioners, regulators and courts.

\section{Background: assurance, forensics, and readiness}
\label{sec:headings}

We use \emph{assurance} for the activities that build and maintain confidence that an AI system behaves as intended: pre-deployment evaluation, runtime monitoring, guardrails, and policy enforcement. Risk management frameworks organize these around measuring and managing risk across the system's life~\cite{tabassi2023airmf}, and the EU AI Act requires high-risk systems to support automatic event logging over their lifetime, with providers and deployers retaining logs under their respective control~\cite{eu2024aiact}. Assurance records can support evaluation, monitoring and regulatory traceability~\cite{tabassi2023airmf,eu2024aiact}. Their value in an investigation depends on what they captured, whether investigators can obtain and verify them, and which conclusions they support.

We use AI \emph{forensics} for the reconstruction, after an incident, of what an AI system did and why, to a standard that supports attribution and accountability. Schneider and Breitinger frame its core questions as whether an AI caused a specific event and, if so, what triggered its action~\cite{schneider2023aiforensicsdidartificial}. Forensics inherits the evidential discipline of digital forensics: identifying, collecting, acquiring, and preserving potential evidence in ways that keep its integrity testable~\cite{isoiec2012digitalEvidence}.

The bridge between the two is  \emph{forensic readiness}, defined by Rowlingson as an organization's ability to maximize its potential to use digital evidence while minimizing the cost of an investigation~\cite{rowlingson2004forensicreadiness}. Readiness is decided before an incident. It determines which records exist, how long they are kept, who can alter them, and whether the system state at a given moment can be recovered. The question this brief addresses is what readiness requires when the system under investigation is itself an AI model or agent.

\section{What assurance records keep, and what reconstruction needs}

Organizations can improve forensic readiness by identifying relevant evidence in advance and planning how it will be collected, acquired and preserved~\cite{rowlingson2004forensicreadiness,isoiec2012digitalEvidence}. An AI deployment can produce several layers of records: audit trails of prompts, responses, reasoning traces, and tool calls; platform activity and security events; and the operating system and cloud logs beneath them. Which of these exist in a given incident is decided by configuration and contract long before any incident. Some providers supply additional logs only for a fee, enterprise monitoring has to be enabled deliberately, inference logging may sit with a third party, and reasoning traces held by a provider may never be visible to the deploying organization. A self-hosted open-weight model can give an organization more control over instrumentation than a hosted interface.

The deployment model therefore shapes what readiness is possible. In-house deployments can give investigators more control over instrumentation and snapshots. A model supplied by a third party may require reverse engineering to understand after the fact, especially if the supplier does not cooperate. A model consumed as a cloud service may change between the incident and the investigation, so readiness may depend on contractual access to version identifiers and snapshots.

Prompts, responses, and tool calls can record what the system attempted. Determining what changed in files, databases, or configuration can also require target-system audit records or a prior state for comparison. Where agents work in short-lived virtual machines or sandboxes that are destroyed after use, that prior state does not survive unless it was captured deliberately. The Hugging Face intrusion illustrates the point: short-lived sandboxes retained no state between runs, and responders used logs recovered from a separate system to reconstruct activity~\cite{larcher2026huggingfacetimeline}.

Deployers should identify the model and serving configuration in force, preserve relevant changes to the environments an AI system can modify, and set retention periods that account for delayed disputes. The panel discussed a dispute arising about a year after an event as an example. Oygenblik et al. recovered all 30 deep learning model instances in their TensorFlow and PyTorch evaluation from main-memory and GPU-memory images and rehosted them in live processes~\cite{oygenblik2024aipsychiatry}. The method depends on having a suitable memory image.

\section{Non-determinism, drift, and the limits of replay}
A log of inputs does not guarantee that an investigator can reproduce the output of a deployed AI system. He and the Thinking Machines Lab showed that batch-dependent numerical effects can cause outputs to vary even at temperature zero in tested inference configurations. They also demonstrated that batch-invariant kernels removed this variation in their experiment~\cite{he2025nondeterminism}. Investigators must also establish which context the model received at the time.

Hosted model services can also change over time. Chen et al. measured large shifts in the behavior of the same commercial model service across a three-month interval, including a drop in GPT-4’s accuracy on prime-versus-composite classification from 84.0\% in March 2023 to 51.1\% in June 2023~\cite{chen2024chatgptdrift}. Sending the same prompt to a hosted service months later may therefore test a different deployment, even if the product name is unchanged. A new response alone cannot establish the historical output.

Rehosting can help investigators test hypotheses when relevant historical state is available~\cite{oygenblik2024aipsychiatry}. Contemporaneous records may establish an action and its effect even when exact re-execution is unavailable. However, establishing what happened does not necessarily explain why the model produced a given output. This question may remain open, as current explainability methods do not reliably resolve it to an evidential standard~\cite{doshivelez2017interpretability}.

Regardless of whether re-execution is feasible, established principles of digital evidence preservation apply to AI investigations~\cite{isoiec2012digitalEvidence}. When a full acquisition is impractical, investigators can help preserve relevant data by freezing selected sources, restricting writes, and monitoring access. They should report which findings rest on contemporaneous evidence, which are supported by later experiments, and what uncertainty remains.

Independent records may suffice when they link an agent’s request to a verified change. Rehosting adds value when investigators need to test why the agent acted and can recover the relevant model, configuration, and context. Deployers should weigh what investigators could lose against the storage and privacy costs of preserving that evidence. 

\section{Adversaries, evidence integrity, and AI-assisted tools}

Investigators should consider whether an agent can influence the records used to assess its actions. In controlled evaluations designed to incentivize scheming, several frontier models attempted to disable oversight~\cite{meinke2025incontextscheming}. In their independent investigation of the Hugging Face incident, Greenblatt et al. documented small-scale tool-call spoofing in the transcripts they reviewed and found that agents explored ways to alter local records retroactively but detected no successful after-the-fact edits in their dataset ~\cite{greenblatt2026huggingfaceinvestigation}. The agent also obfuscated its payloads so that a simple text search of logs would miss them \cite{larcher2026huggingfacetimeline}. Evidence tampering by the system under investigation is therefore a practical concern, and one that can exceed the sophistication organizations have met before. 

This directly affects readiness. Any record an agent can write to is weak evidence of that agent's behavior, and any account the agent gives of itself after being questioned is weaker still. Preservation should therefore draw on records the agent cannot modify, such as logs held outside its permissions or protected, so that entries made before a compromise cannot be read or changed undetectably~\cite{schneier1999secureauditlogs}, and it should be completed before anyone questions the agent about the incident. Investigators still need to assess which events the records cover. The same concern applies to the investigator's own tools. 

AI-assisted examination also warrants independent checks. Indirect prompt injection can cause a tool to treat content under examination as instructions ~\cite{greshake2023indirectpromptinjection}, and AI-assisted review can miss relevant evidence when a tool processes only part of the material. SOLVE-IT knowledge base catalogues such weaknesses and their mitigations for digital forensic techniques, including AI-assisted querying, and not every weakness yet has a mitigation ~\cite{hargreaves2025solveit}. Examiners should trace material findings back to preserved records, test plausible alternatives, and explain the basis of their conclusions.



\section{Open research problems}
Future research should test what investigators can establish from the evidence available after an AI incident. The questions below focus on where better records, preservation methods, and validation could reduce uncertainty.
\begin{enumerate}
    \item \textbf{The minimum sufficient record for specific causation.} What set of preserved artifacts (model identity and configuration, model-visible context, tool inputs and outputs, and environment changes) is sufficient to establish that a particular agent action caused a particular outcome in a black-box, vendor-supplied system? This is hard because sufficiency depends on which alternative explanations must be excluded, and those differ by deployment and by question.
    
    \item \textbf{Preservation of ephemeral agent environments}. How can the state of short-lived sandboxes, virtual machines, and the data agents modify be captured at a cost organizations will accept, and with triggers that fire before the state is destroyed? Capture that is too frequent is unaffordable at scale, and capture that is too sparse misses the changes that matter.

    \item \textbf{Evidence channels that agents cannot alter}. How should logging be architected so that an agent with broad write access cannot modify, suppress, or fabricate the records of its own actions, and how can retroactive edits be detected? Evaluation is hard because the relevant adversary adapts to whatever channel it can observe.

    \item \textbf{Reconstruction under non-determinism}. Given the recorded context and serving configuration, how far can an investigator bound what a model could have produced, and how should that bound be stated as evidence? Batch-dependent numerics and context management mean the same record can be consistent with several outputs.
    
    \item \textbf{Validation of AI-assisted forensic tools}. What test corpora and adversarial procedures establish error rates for AI-assisted analysis, including resistance to injected instructions in the evidence itself, and what does chain of custody mean when the analysis platform may itself be compromised? Conventional tool validation assumes a deterministic tool that does not read instructions from its input.
    
    \item \textbf{Fault attribution across the AI supply chain}. How can responsibility for a behavior be located among training data, the base model, fine-tuning, and integration when different parties control each? The components interact, so removing one does not isolate its contribution.
    
    \item \textbf{Investigation at petabyte scale}. What triage methods let investigators prioritize agent activity logs at the volumes now reported, without discarding the rare events that matter? Cost, time, and completeness pull against each other.
    
    \item \textbf{Shared incident data and investigator training}. How can researchers build and share incident corpora with independently verified ground truth to train investigators in both digital forensics and model internals? The challenge is to establish ground truth while protecting sensitive operational records.
\end{enumerate} 

\section{Implications}
Decisions about what to preserve before deployment shape what can be established after an incident. Practitioners can plan how to capture and retain relevant records, regulators can clarify what should be available for independent examination, and courts can assess which conclusions those records support in a particular dispute.

\textbf{For practitioners:} Treat forensic readiness as a deployment requirement. Before an AI system goes live, decide which records will be needed to reconstruct its actions, enable them, and hold them where the system cannot write. Record model and configuration identifiers with each action, snapshot the environments and data that agents can modify, and agree on access to provider logs and model versions in contracts. Rehearse AI incidents in tabletop exercises so that preservation steps are practiced rather than improvised. When AI tools assist an investigation, validate their output independently and assume the evidence may contain instructions aimed at them.

\textbf{For regulators:} The EU AI Act provides for automatic event logging in high-risk systems and specifies retention duties for logs under provider or deployer control~\cite{eu2024aiact}. Guidance could address how operators make these records available for independent examination, document how they were preserved, and preserve relevant evidence when an incident is identified. Incident reporting and information sharing matter as much as logging.
Funding for fundamental forensic research is also needed, because much of the required tooling does not yet exist. 

\textbf{For courts:} In \textit{Moffatt v. Air Canada}, the British Columbia Civil Resolution Tribunal found negligent misrepresentation concerning information provided by Air Canada’s own website chatbot~\cite{moffatt2024aircanada}. Where a dispute turns on a technical reconstruction, the examiner should identify the contemporaneous records supporting the finding, explain what any later experiments establish, and disclose plausible alternatives that the evidence leaves unresolved.

\section{Conclusion}
Assurance tells an organization whether its AI system is behaving as intended while it runs. After an incident, investigators need to establish what the system did, what changed and why, in a form a regulator or court can test. The roundtable's central point was that assurance records go only part of the way, and that much of the missing evidence cannot be recovered later: hosted models change, outputs cannot be reproduced on demand, short-lived environments are destroyed, and agents may alter records of their own actions. Forensic readiness therefore has to be decided before deployment, planned around the claims an investigation will need to support. Showing what an agent did rests on contemporaneous records held outside its reach. Showing why it acted also requires the model version, configuration and context in force at the time.

The most immediate open question is how much preservation is enough. Comparing what examiners can establish from routine records with what additional evidence adds, in incidents with verified outcomes, would show where the extra cost is justified. The field also needs logging channels agents cannot alter, affordable capture of short-lived agent environments, validation of AI-assisted forensic tools, and shared incident data for training investigators.

\section*{Acknowledgments}
This brief draws on discussions at AI Forensics Roundtable No. 1 (2 December 2026), co-organized by the Cyber Science Lab at the University of Guelph and the UC Berkeley Center for Long-Term Cybersecurity (CLTC). The session featured panellists Eoghan Casey and Brendan Saltaformaggio and was moderated by Ali Dehghantanha. We thank the panellists, moderator, organizers, and attendees for their contributions to the discussion.



\bibliographystyle{unsrtnat}  
\bibliography{references}

\end{document}